\documentclass[trackchanges, twocolumn]{aastex701}

\usepackage{amsmath}
\begin{document}

\title{Spatially Resolved Stellar Feedback in Galactic \ion{H}{2} Regions: Insights from W4}

\author[orcid=0009-0004-1948-2158]{Shichao Han}
\affiliation{National Astronomical Observatories, Chinese Academy of Sciences, Beijing 100101, People’s Republic of China}
\affiliation{Kapteyn Astronomical Institute, University of Groningen, Postbus 800, 9700 AV Groningen, The Netherlands}
\email{hanshichao2000@gmai.com}  

\author[orcid=0009-0000-6954-9825]{Yunning Zhao}
\affiliation{National Astronomical Observatories, Chinese Academy of Sciences, Beijing 100101, People’s Republic of China}
\affiliation{School of Astronomy and Space Science, University of Chinese Academy of Sciences, Beijing 100049, People’s Republic of China}
\email{}

\author[]{Wenfeng Wen} 
\affiliation{College of Engineering Physics, Shenzhen Technology University, Shenzhen 518118, People's Republic of China}
\email{}

\author[orcid=0009-0004-6271-4321]{Tao Jing}
\affiliation{Department of Astronomy, Tsinghua University, Beijing 100084, People’s Republic of China}
\affiliation{Department of Physics, The Chinese University of Hong Kong, Shatin, New Territories, Hong Kong SAR, People’s Republic of China}
\email{}

\author[orcid=0000-0002-1783-957X]{Wei Zhang{$^\dagger$}} 
\affiliation{National Astronomical Observatories, Chinese Academy of Sciences, Beijing 100101, People’s Republic of China}
\email{Wei Zhang{$^\dagger$}, xtwfn@bao.ac.cn}

\author{Cheng Li}
\affiliation{Department of Astronomy, Tsinghua University, Beijing 100084, People’s Republic of China}
\email{cli2015@tsinghua.edu.cn}

\author[orcid=0009-0005-9546-4573]{Zheng Zheng}
\affiliation{National Astronomical Observatories,  Chinese Academy of Sciences, Beijing 100101, People’s Republic of China}
\affiliation{State Key Laboratory of Radio Astronomy and Technology, National Astronomical Observatories, Chinese Academy of Sciences, Beijing 100101, People’s Republic of China}
\email{}

\author{Aiyuan Yang}
\affiliation{National Astronomical Observatories,  Chinese Academy of Sciences, Beijing 100101, People’s Republic of China}
\affiliation{State Key Laboratory of Radio Astronomy and Technology, National Astronomical Observatories, Chinese Academy of Sciences, Beijing 100101, People’s Republic of China}
\email{}

\author[orcid=0000-0003-4897-4106]{Yanli Ai} 
\affiliation{College of Engineering Physics, Shenzhen Technology University, Shenzhen 518118, People's Republic of China}
\email{}

\author[orcid=0000-0002-6610-5265]{Yanxia Zhang} 
\affiliation{National Astronomical Observatories, Chinese Academy of Sciences, Beijing 100101, People’s Republic of China}
\email{}

\author[orcid=0009-0008-1361-4825]{Shiming Wen}
\affiliation{National Astronomical Observatories, Chinese Academy of Sciences, Beijing 100101, People’s Republic of China}
\email{}

\author{Juanjuan Ren}
\affiliation{National Astronomical Observatories,  Chinese Academy of Sciences, Beijing 100101, People’s Republic of China}
\email{}

\author{Jianjun Chen}
\affiliation{National Astronomical Observatories,  Chinese Academy of Sciences, Beijing 100101, People’s Republic of China}
\email{}

\author{Hong Wu}
\affiliation{National Astronomical Observatories, Chinese Academy of Sciences, Beijing 100101, People’s Republic of China}
\email{}

\email[show]{Wei Zhang{$^\dagger$}, xtwfn@bao.ac.cn}

\begin{abstract}

Stellar feedback regulates the evolution of \ion{H}{2} regions. Although the relative importance of different feedback processes has been studied in nearby extragalactic \ion{H}{2} regions, spatially resolved measurements within Galactic \ion{H}{2} regions remain limited. Using an OB-star catalog, optical nebular spectra, infrared images, and X-ray observations, we map the pressures of direct stellar radiation ($P_{\rm dir}$), dust-processed radiation ($P_{\rm IR}$), warm ionized gas ($P_{\rm HII}$), and hot gas ($P_{\rm X}$) in W4, a giant Galactic \ion{H}{2} region powered by the cluster IC~1805. Based on three-dimensional separations from 333 OB stars and the adopted catalog distances, $P_{\rm dir}$ decreases with projected distance $r$ from IC~1805 as $r^{-1.08\pm0.03}$. The $P_{\rm IR}$ map shows relatively low values along substantial portions of the shell but tends to increase radially beyond 25--30~pc. $P_{\rm HII}$ is locally enhanced along the swept-up shell but shows no monotonic radial trend, while the available $P_{\rm X}$ measurements show no clear radial trend. Comparing the four components, $P_{\rm IR}$ exceeds $P_{\rm dir}$ in every radial bin, including the innermost 3--4~pc bin, by more than two orders of magnitude near the outer boundary. Where measured, $P_{\rm HII}$ and $P_{\rm X}$ generally lie between them. The inferred PAH mass fraction has a median of 2.65\% and generally increases from approximately 2\%--2.5\% within 20~pc to about 3\%--3.5\% beyond 35~pc, although the trend is not monotonic. Applying this analysis to a larger, consistently analyzed sample of Galactic \ion{H}{2} regions will help establish how the balance of feedback pressures varies with physical properties and evolutionary stage.

\end{abstract}


\section{Introduction}

Massive stars return substantial amounts of energy and momentum to the interstellar medium (ISM) through radiation, stellar winds, and supernova explosions, while protostellar outflows contribute at earlier stages \citep{2019ARA&A..57..227K}. Star formation in molecular clouds proceeds slowly and inefficiently compared with the rate expected from unrestricted gravitational collapse \citep{1974ApJ...192L.149Z,1997ApJ...476..166W,2007ApJ...654..304K}. By heating, ionizing, accelerating, and dispersing the surrounding gas, feedback can limit the fraction of a cloud converted into stars and eventually disrupt the natal cloud \citep{2014prpl.conf..243K}. {Simulations further show that feedback from massive stars formed early in a cloud can reduce subsequent star formation and inhibit hierarchical cluster assembly \citep{2023ApJ...944..211L}.} Its effects are not exclusively suppressive, however. Expanding ionization fronts and shocks can collect and compress gas into dense shells and clumps, some of which may become gravitationally unstable and form a subsequent generation of stars \citep{1977ApJ...214..725E,2005A&A...433..565D,2007MNRAS.375.1291D}. {In the Galactic \ion{H}{2} region RCW~120, an expanding shell provides observational evidence that triggered star formation can proceed on short timescales \citep{2021SciA....7.9511L}.}

The wide range of spatial and temporal scales involved makes stellar feedback difficult to model. At the scales of individual stars and molecular clouds, simulations can follow how radiation affects accretion onto massive stars and how photoionization and winds reshape the cloud and alter its star-formation history \citep{2014MNRAS.442..694D,2016MNRAS.463.2553R}. Galaxy simulations cannot resolve most of this physics and instead rely on numerical or subgrid prescriptions. The choice and implementation of these prescriptions can strongly affect the resulting galaxy properties \citep{2014Natur.509..177V,2018MNRAS.477.1578H}. Measurements in individual star-forming regions are therefore needed both to test these calculations and to establish which feedback channels matter under a given set of physical conditions.

One observational approach is to compare the pressures associated with direct stellar radiation, dust-reprocessed radiation, warm ionized gas, and hot X-ray-emitting gas. Using high-resolution multiwavelength observations of 30~Doradus, \citet{2011ApJ...731...91L} mapped these pressure terms across the nebula. Direct radiation pressure is strongest near the central cluster, whereas warm-gas pressure becomes more important at larger radii. Later work extended this comparison to larger samples of \ion{H}{2} regions in the Magellanic Clouds \citep{2014ApJ...795..121L} and to integral-field spectroscopic data \citep{2019MNRAS.486.5263M,2022A&A...666A..29D}. These studies show that the balance among the pressure terms differs from region to region and is likely related to both physical conditions and evolutionary state. {Observations of Galactic regions provide complementary evidence that wind-heated gas is often poorly confined. Diffuse X-ray emission in M17 and the Rosette Nebula traces hot plasma flowing out of their cavities \citep{2003ApJ...593..874T}. Modeling of M17 shows that hot-gas and radiation pressures compress a magnetically supported photodissociation region (PDR) \citep{2007ApJ...658.1119P}, while an empirical wind-energy budget for four massive clusters suggests that turbulent mixing or hot-gas leakage can remove much of the injected wind energy \citep{2014MNRAS.442.2701R}.} {A recent FAST H~I study of Orion's Veil bubble provided a spatially resolved comparison within a single region: the photoionization-driven and wind-driven sectors expand at 10.9 and 13.8~km~s$^{-1}$, respectively, and their inferred kinetic energies have a ratio of approximately 1:2 \citep{2026SciA...12.0787L}. This result shows that distinct feedback mechanisms can make substantial, spatially varying contributions within the same \ion{H}{2} region.} {At smaller radii, \citet{2021ApJ...908...68O} compared the same pressure components for 106 young Galactic \ion{H}{2} regions and found that dust-processed radiation pressure dominates most of the sample. Although the regions were resolved as individual sources in the CORNISH observations, they were not sufficiently resolved to map their internal structure, and the pressures were instead averaged over each region.} {At sub-pc scales, \citet{2026arXiv260827913Z} found that direct radiation dominates the outward pressure in an ultra-compact \ion{H}{2} region, while the surrounding dense filament confines its expansion.} Spatially resolved comparisons of multiple pressure components across entire Galactic \ion{H}{2} regions remain limited, in part because their large angular sizes make uniform multiwavelength coverage difficult to obtain.

W4 is a giant \ion{H}{2} region in the Perseus arm. It contains the young open cluster IC~1805 and lies at the base of a vertically extended superbubble. The often-quoted scale of approximately 230~pc is the distance from IC~1805 to the upper cap of this superbubble, rather than the diameter of the W4 \ion{H}{2} region \citep{1996Natur.380..687N,1997ApJS..108..279N,1997ApJ...474L..31D,2007ApJ...656..914W}. A much larger H$\alpha$ loop, extending roughly 1.3~kpc above the Galactic plane, has also been linked to star formation in the W3/W4/W5 complex \citep{2001ApJ...558L.101R}. The large angular extent of W4 makes it possible to distinguish the central cavity, the bright ionized shell, and the surrounding material. Available infrared observations cover most of the nebula, while optical spectroscopy provides discrete spatial sampling through fibers, and X-ray observations cover the central and adjacent regions. W4 is therefore a useful Galactic test case for comparing feedback pressures on resolved physical scales. Here we map the four pressure components across their respective observational footprints in W4 and examine their variation with distance from IC~1805.

This paper is organized as follows. Section~\ref{sec:data} describes the OB-star catalog and the optical, infrared, and X-ray data. Section~\ref{sec:method} presents the methods used to estimate the four pressure components, and Section~\ref{sec:results} describes their spatial distributions and radial profiles. We discuss the physical interpretation and limitations of the measurements in Section~\ref{sec:discussion} and summarize our conclusions in Section~\ref{sec:conclusion}.

\section{Data} \label{sec:data}

\subsection{Distance and OB-Star Catalog}\label{subsec:obcatalog}

{The adopted distance to IC~1805 and W4 is $2108^{+129}_{-115}$~pc \citep{2023A&A...671A..36A}. As part of their hybrid non-LTE spectroscopic study of late O-type stars, \citet{2023A&A...671A..36A} compiled 51 candidate IC~1805 members of spectral type B3 or earlier, retained 29 stars after applying membership and Gaia EDR3 astrometric-quality criteria, and inferred the cluster distance from their mean parallax.} This value is consistent with earlier estimates of about 2.3~kpc \citep{1983JKAS...16....7K,1995ApJ...454..151M,1995JKAS...28..119S,2008hsf1.book..264M} and $2.4\pm0.2$~kpc \citep{2017ApJS..230....3S}.

To identify the massive stars associated with W4, we assembled an OB-star catalog following \citet{2026AJ....172..168Z}. It combines the LAMOST spectroscopic catalog \citep{2019ApJS..241...32L}, the Gaia EDR3 catalog of \citet{2021A&A...645L...8X}, and stars retrieved from SIMBAD on the basis of their spectral types \citep{2000A&AS..143....9W}. Duplicate entries were identified using Gaia EDR3 source identifiers or, for entries without a valid identifier, a positional matching radius of $1\arcsec$. Within each matched group, we retained the LAMOST entry when available, followed in priority by the Gaia-catalog and SIMBAD entries. We adopted Gaia EDR3 photogeometric distances for the matched stars \citep{2021AJ....161..147B}.

\begin{figure}[ht!]
\centering
\includegraphics[width=1.0\columnwidth]{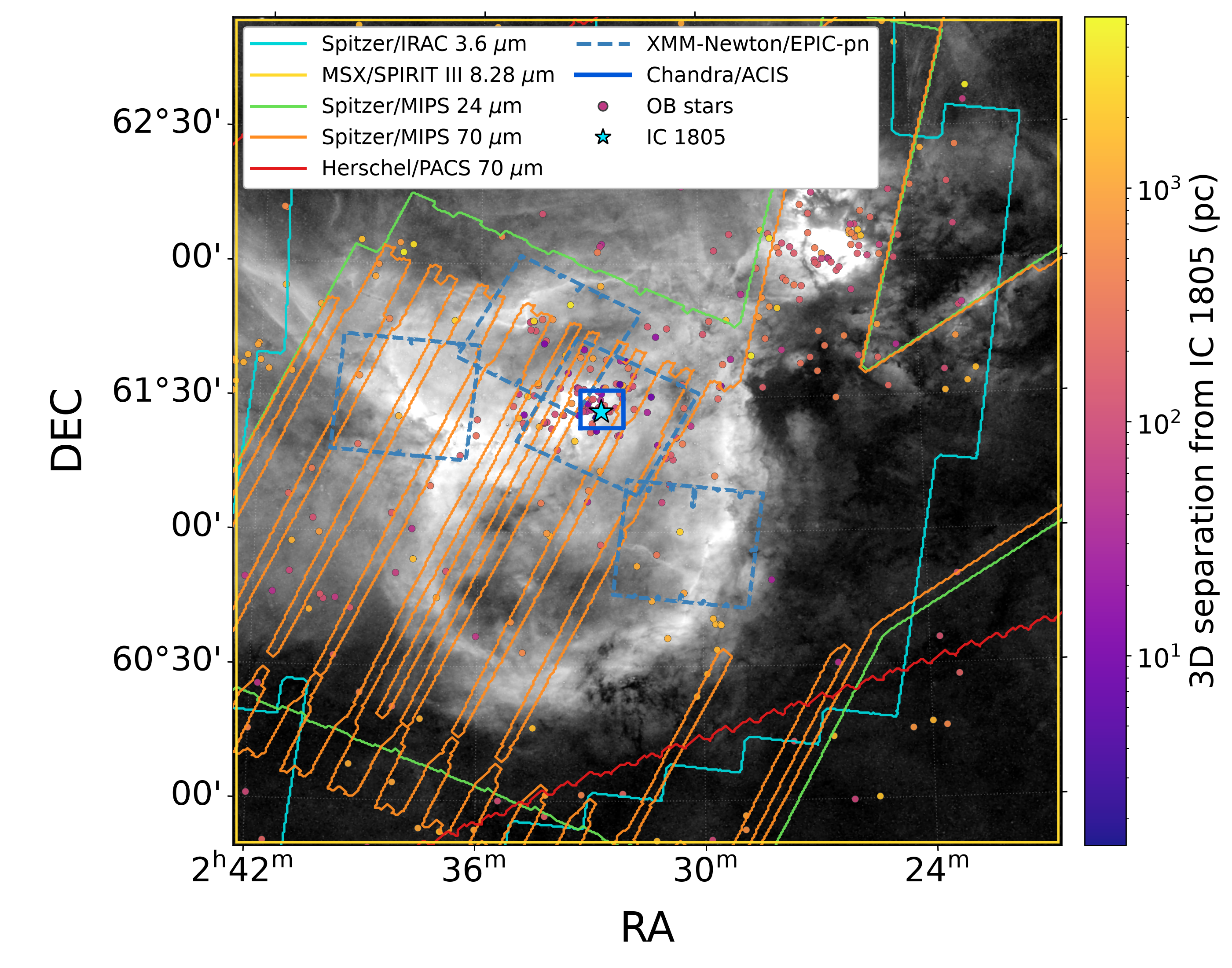}
\caption{{Multiwavelength coverage of W4. The outlines show the footprints of the Spitzer/IRAC 3.6~$\mu$m, MSX/SPIRIT III 8.28~$\mu$m, Spitzer/MIPS 24 and 70~$\mu$m, Herschel/PACS 70~$\mu$m, XMM-Newton/EPIC-pn, and Chandra/ACIS observations. The colored circles mark the 349 unique catalog OB stars in the displayed field. Color indicates their three-dimensional separation from IC~1805. Of these, 333 have usable luminosities and enter the direct-radiation calculation. The cyan star marks IC~1805. The background is the NSNS DR0.2 H$\alpha$ image \citep{2025RNAAS...9..227Z}.}}
\label{fig:footprints}
\end{figure}

{The updated, duplicate-cleaned catalog contains 349 OB stars within the field of view shown in Figure~\ref{fig:footprints}. We retain all of them as possible contributors to the W4 radiation field rather than impose a cluster-membership cut based on distance. Sixteen lack a usable bolometric luminosity, leaving 333 stars for the pressure calculation. Their individual distances enter the three-dimensional star--cell separations, so foreground and background objects contribute less than they would if placed at the W4 distance.}

Their positions and three-dimensional separations from IC~1805 are shown in Figure~\ref{fig:footprints} on an H$\alpha$ image from NSNS DR0.2 \citep{2025RNAAS...9..227Z}. Their projected distribution extends across the field rather than being confined to the cluster core.

\subsection{Infrared Imaging}

\begin{figure*}[ht!]
\centering
\includegraphics[width=1.0\textwidth]{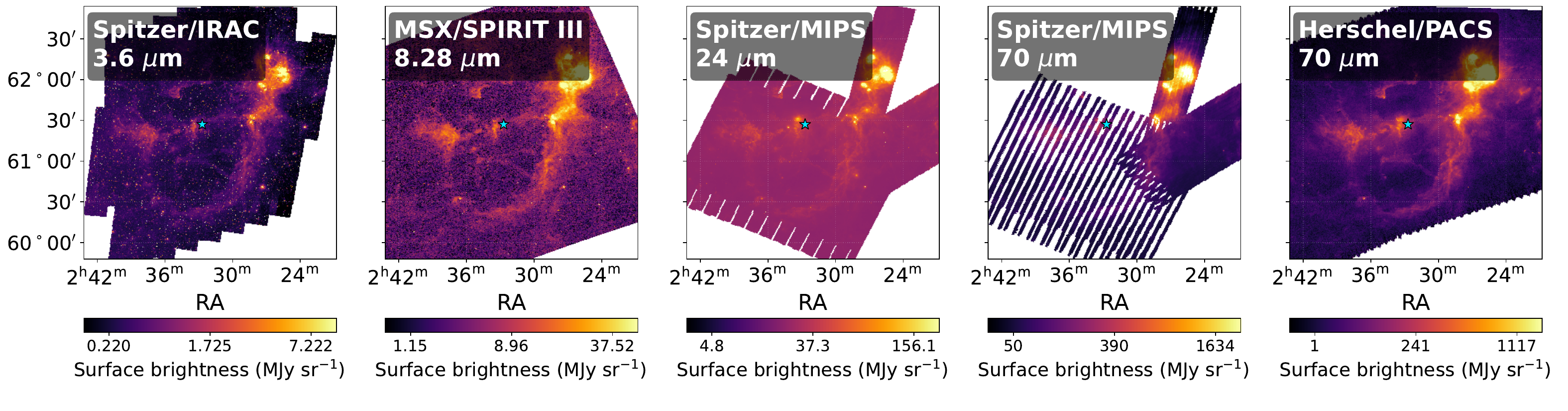}
\caption{{Infrared mosaics of W4. The panels show the original Spitzer/IRAC 3.6~$\mu$m, MSX/SPIRIT III 8.28~$\mu$m, Spitzer/MIPS 24 and 70~$\mu$m, and Herschel/PACS 70~$\mu$m images. Each panel has an independent surface-brightness scale in units of MJy~sr$^{-1}$. The cyan star marks IC~1805.}}
\label{fig:5band}
\end{figure*}

{No single infrared facility provides complete coverage of W4 in all four bands required by the method of \citet{2011ApJ...731...91L}, nominally centered at 3.6, 7.9, 24, and 70~$\mu$m. We therefore use the Spitzer/IRAC 3.6~$\mu$m, MSX/SPIRIT~III 8.28~$\mu$m, Spitzer/MIPS 24~$\mu$m, and Herschel/PACS 70~$\mu$m mosaics as the input images \citep{2004ApJS..154...10F,2001AJ....121.2819P,2004ApJS..154...25R,2010A&A...518L...2P}. The Spitzer/MIPS 70~$\mu$m mosaic provides an independent comparison and is used to place the PACS 70~$\mu$m image on the MIPS surface-brightness scale. PACS is retained as the adopted 70~$\mu$m science image because its spatial coverage is substantially more complete. These datasets and their delivered angular sampling are summarized in Table~\ref{tab:IR_obs}. Their footprints are marked in Figure~\ref{fig:footprints}, and the five native mosaics are shown in Figure~\ref{fig:5band}.}

\begin{deluxetable*}{rccc}
\tablewidth{0pt}
\tablecaption{{Infrared Imaging Data Used or Considered in This Work.} \label{tab:IR_obs}}
\tablehead{
\colhead{Facility/Instrument} & \colhead{Wavelength} & \colhead{Spatial resolution} & \colhead{Pixel scale}\\
\colhead{} & \colhead{$\mu\rm m$} & \colhead{arcsec} & \colhead{arcsec/pix}
}
\startdata
{Spitzer/IRAC} & {3.6} & {1.95} & {0.6} \\
{MSX/SPIRIT III} & {8.28} & {20} & {6} \\
{Spitzer/MIPS} & {24} & {5.9} & {2.45} \\
{Spitzer/MIPS} & {70} & {18} & {4} \\
{Herschel/PACS} & {70} & {$8.8\times9.6$} & {3.2} \\
\enddata
\tablecomments{{The spatial resolutions are the official values appropriate to the delivered IRAC, MSX, MIPS, and PACS products. The pixel scales are measured from the WCS information in the native mosaic headers.}}
\end{deluxetable*}

{The native images have different angular resolutions and pixel scales, as listed in Table~\ref{tab:IR_obs}. Before cross-band comparison and cell photometry, we convolved the IRAC 3.6~$\mu$m and MIPS 24~$\mu$m images to the 18$\arcsec$ MIPS 70~$\mu$m point-spread function and smoothed the PACS 70~$\mu$m image to the same resolution. The MSX 8.28~$\mu$m image was retained at its native resolution of approximately 20$\arcsec$. We then reprojected all science and coverage maps onto the native MIPS 70~$\mu$m grid with a pixel scale of 4$\arcsec$. The four-band measurements therefore use aligned images with effective angular resolutions of approximately 18--20$\arcsec$.}

{The two Level-2.5 PACS 70~$\mu$m maps show a median offset of 37.36~MJy~sr$^{-1}$ in their overlap. Before mosaicking, we shifted the valid pixels of the lower-level map (Map~2) to match Map~1. This correction aligns their relative zero levels but does not establish an absolute zero point. The combined mosaic may therefore retain a systematic offset relative to independent data.}

\begin{figure}[ht!]
\centering
\includegraphics[width=\columnwidth]{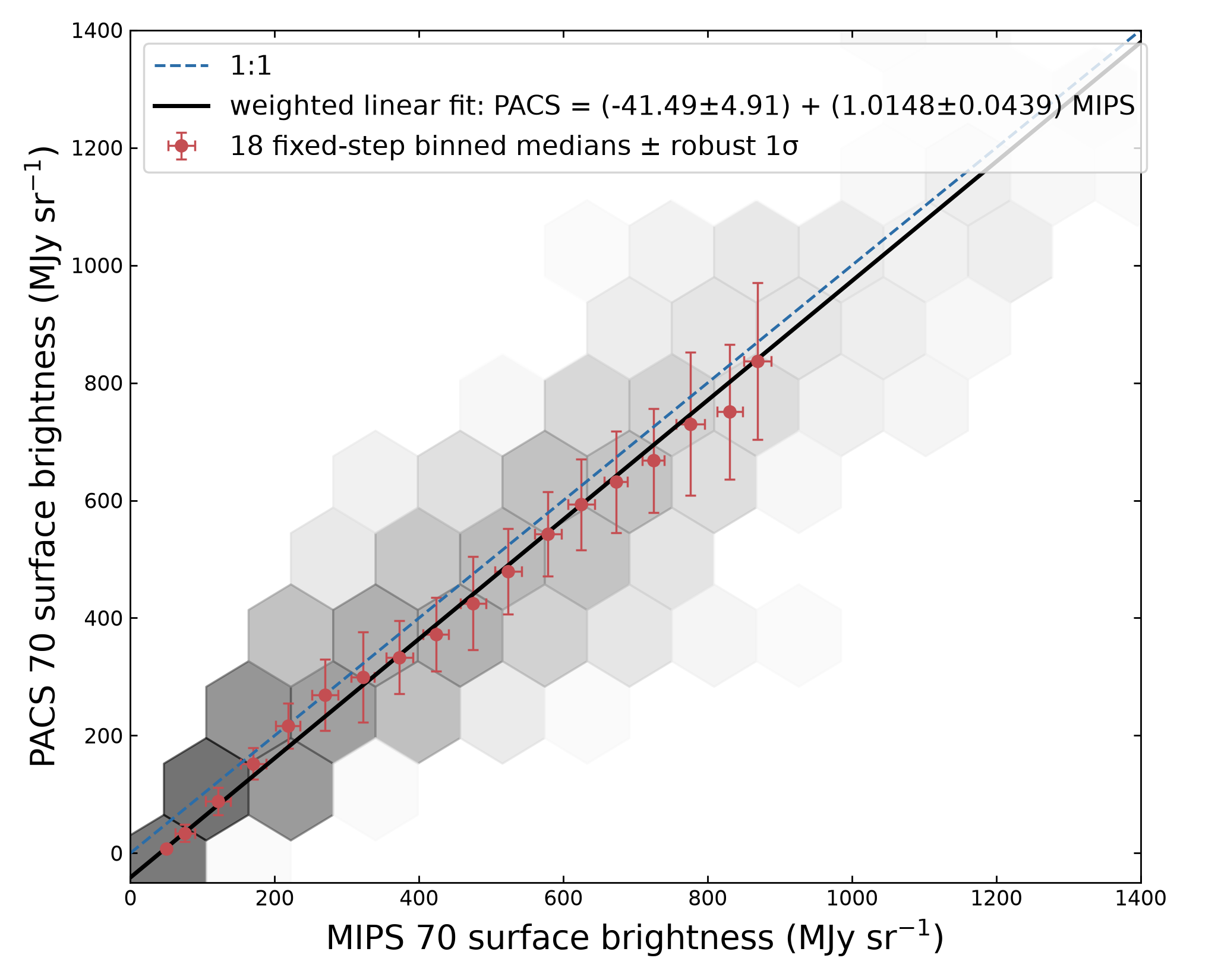}
\caption{{Comparison of MIPS and PACS 70~$\mu$m surface brightness in their common valid-pixel area. Gray hexagons show the pixel-density distribution, red points and error bars show the medians and robust $1\sigma$ scatters in fixed 50~MJy~sr$^{-1}$ bins, the black line is the scatter-weighted linear fit, and the blue dashed line marks equality. The fitted slope is consistent with unity, so the correction is dominated by an additive systematic offset between the two surface-brightness zero points.}}
\label{fig:pacs_mips_recalib}
\end{figure}

{To place the combined PACS 70~$\mu$m measurements on the empirical surface-brightness scale of MIPS 70~$\mu$m, we compared all valid pixels in their common coverage. We divided the MIPS 70~$\mu$m surface brightness into fixed-width bins of 50~MJy~sr$^{-1}$, calculated the median PACS and MIPS surface brightness and robust $1\sigma$ scatter in each populated bin, and fitted the 18 binned measurements with a scatter-weighted linear relation (Figure~\ref{fig:pacs_mips_recalib}). The result is}
\begin{equation}
 I_{\rm PACS70}=(-41.49\pm4.91)+(1.0148\pm0.0439)I_{\rm MIPS70},
\end{equation}
{where both intensities are in MJy~sr$^{-1}$. The fitted slope, $1.0148\pm0.0439$, is consistent with unity. Thus, PACS and MIPS show essentially the same relative surface-brightness scaling over their common intensity range, and the cross-calibration is dominated by an additive systematic offset between their surface-brightness zero points. We nevertheless retain the complete fitted relation, including the small slope correction, and use $I_{\rm PACS70,recal}=(I_{\rm PACS70}+41.49)/1.0148$ in the subsequent analysis. This is an internal empirical cross-calibration rather than a new absolute calibration. PACS 70~$\mu$m remains the adopted far-infrared science image because it provides substantially more complete coverage of W4 than MIPS 70~$\mu$m.}

\subsection{Optical Nebular Spectroscopy}

The warm-gas analysis uses optical spectra from the LAMOST Medium-Resolution Spectroscopic Survey of Galactic Nebulae (MRS-N), in place of the radio data used by \citet{2011ApJ...731...91L}. MRS-N targets \ion{H}{2} regions \citep{2025AJ....169..257Z,2026AJ....172..168Z}, supernova remnants, diffuse ionized gas (DIG) \citep{2025AJ....169...95W}, and other Galactic emission nebulae. It is designed to cover about 1700~deg$^{2}$ over $40^{\circ}<l<215^{\circ}$ and $-5^{\circ}<b<5^{\circ}$. The blue and red arms span 4950--5350 and 6300--6800~\AA, respectively, at $R\sim7500$ \citep{2021RAA....21...96W,2021RAA....21...51R,2021RAA....21..280Z,2022RAA....22g5015W}.

The optical sample comprises 2494 MRS-N spectra toward W4. To remove foreground and background DIG emission, we constructed a representative DIG spectrum using off-source spectra with the weakest [N,{\sc II}]~$\lambda6584$ emission selected from multiple observations of the W4 region. The resulting DIG spectrum was then subtracted from each spectrum toward W4. The reduction follows \citet{2026RAA....26e5010M} and \citet{2026AJ....172..168Z}. We fitted Gaussian profiles to H$\alpha$, [N\,{\sc II}]~$\lambda6584$, and [S\,{\sc II}]~$\lambda\lambda6717,6731$. The analysis requires line widths and ratios rather than absolute fluxes: the H$\alpha$ and [N\,{\sc II}] widths provide the electron temperature, and the [S\,{\sc II}] ratio provides the electron density.

\subsection{X-Ray Observations}

W4 has been observed with Chandra/ACIS and XMM-Newton/EPIC-pn. The Chandra exposure (ObsID~7033) is confined to the central region around IC~1805. Four XMM-Newton observations (ObsIDs 0740020101, 0311200201, 0311200101, and 0692080201) cover a larger, though still incomplete, area (Figure~\ref{fig:footprints}). We use the XMM-Newton data for the spatial analysis and the Chandra spectrum as a check on the central region. The Chandra and XMM-Newton datasets were reduced with standard pipelines using CIAO and SAS, respectively. After filtering out background-flare intervals and masking point-source contributions, we extracted spectra of the diffuse emission from carefully chosen source apertures, with background estimates obtained from nearby source-free regions. Response matrices (RMFs and ARFs) were generated consistently for all extracted spectra.

\section{Methodology} \label{sec:method}
Following \citet{2011ApJ...731...91L}, we compare the pressures associated with direct stellar radiation, dust-processed radiation, warm ionized gas, and hot X-ray-emitting gas. We do not include protostellar outflows or jets, whose dynamical effects are most important in lower-mass clusters and at earlier evolutionary stages \citep{2007ApJ...659.1394M}.

\begin{figure}[ht!]
\centering
\includegraphics[width=\columnwidth]{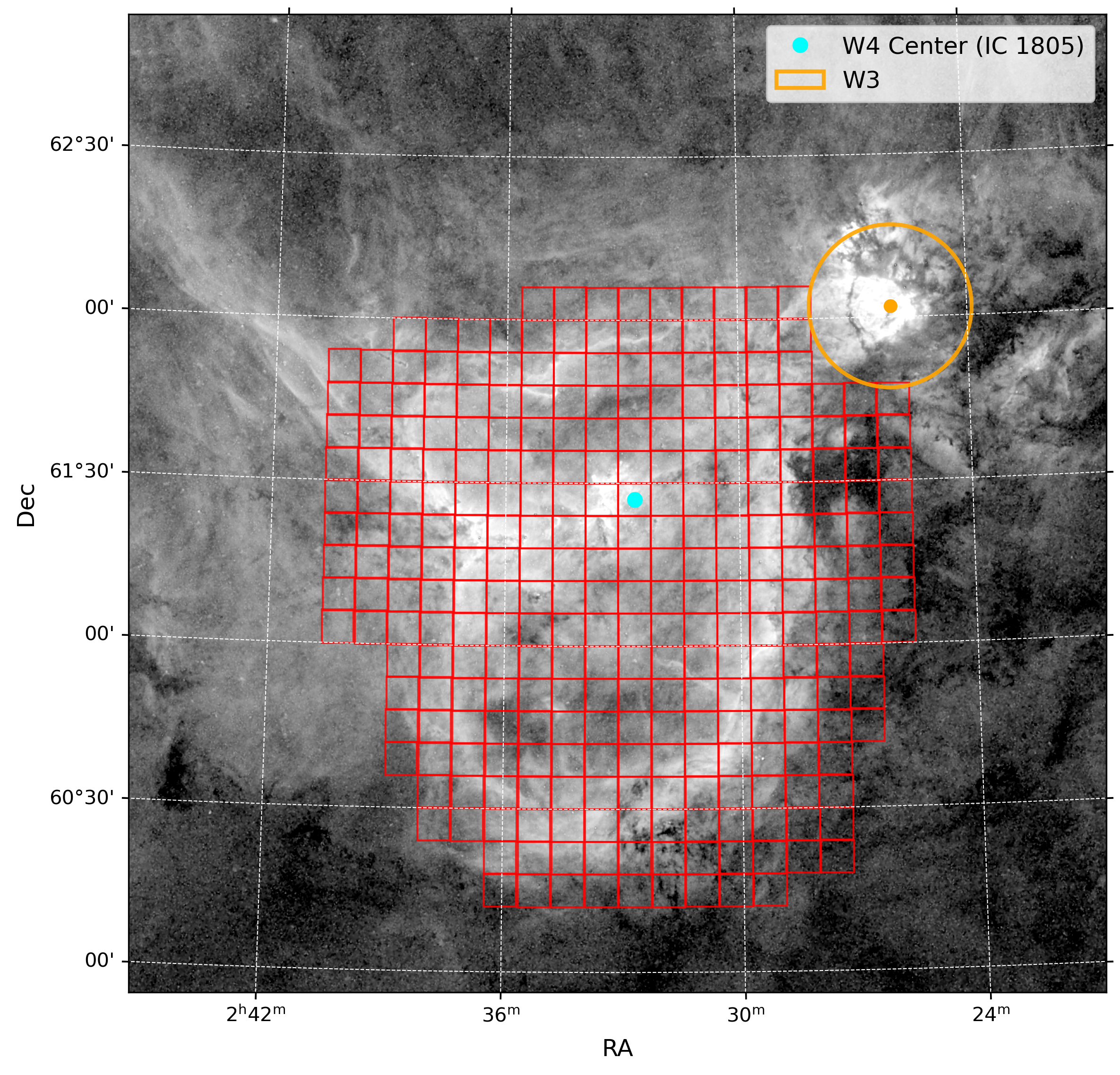}
\caption{The 286 spatial cells used in the analysis (red grid). The cyan point marks IC~1805, and the orange circle encloses the masked portion of W3. The background is the NSNS DR0.2 H$\alpha$ image \citep{2025RNAAS...9..227Z}.}
\label{fig:regions}
\end{figure}

The spatial analysis uses 286 square cells across W4, each $6\arcmin$ on a side (Figure~\ref{fig:regions}). {At 2108~pc, one cell spans about 3.7~pc.} This angular size is twice the minimum separation of approximately $3\arcmin$ between LAMOST fiber centers \citep{2025AJ....169...95W} and balances spatial resolution against the number of spectra per cell. The sampling is not uniform, so the number of spectra varies among cells. The cyan point marks IC~1805 at R.A. $=02^{\mathrm{h}}32^{\mathrm{m}}42^{\mathrm{s}}$ and decl. $=+61^\circ27'00''$. We mask a $15\arcmin$-diameter circle centered on W3 to avoid emission from the neighboring complex.

\subsection{Direct Radiation Pressure} \label{subsec:direct}

The direct radiation pressure is estimated following \citet{2011ApJ...731...91L}, assuming that the stellar radiation is unattenuated before it reaches a given cell:

\begin{equation}
    P_{\mathrm{dir}}=\sum_i\frac{L_{{\rm bol},i}}{4\pi r_i^2 c},
    \label{eq:pdir}
\end{equation}

\noindent where $L_{{\rm bol},i}$ is the bolometric luminosity of star $i$, $r_i$ is its three-dimensional separation from the cell center, and $c$ is the speed of light. We sum the contributions of the 333 stars with positive, finite distances and bolometric luminosities. Each cell is placed at the adopted W4 distance of 2108~pc, while each star retains its catalog distance.

OB stars dominate the ultraviolet radiation field and hence the direct radiation pressure \citep{2018ApJ...859...68K}. We therefore use the OB-star catalog described in Section~\ref{subsec:obcatalog} and omit stars of later spectral types in this field from the calculation. We estimate $L_{\rm bol}$ through three complementary routes. For stars with spectral classifications, we use the empirical relations among spectral type, luminosity class, effective temperature, and bolometric luminosity from \citet{1987A&A...177..217D}. For stars with LAMOST effective temperatures, we derive the extinction-corrected absolute $V$-band magnitude, apply the corresponding temperature-dependent bolometric correction, and convert the resulting bolometric magnitude to luminosity. For the remaining stars with $UBV$ photometry, we estimate the color excess and visual extinction following \citet{1993AJ....106.1471P}, use the Johnson $Q$ parameter to estimate the effective temperature \citep{1953ApJ...117..313J}, and then apply the same bolometric-correction procedure. When more than one estimate is available, we adopt the value based on spectral classification, followed by the LAMOST-temperature and $UBV$-color estimates.

\begin{figure*}[!t]
\centering
\includegraphics[width=0.95\textwidth]{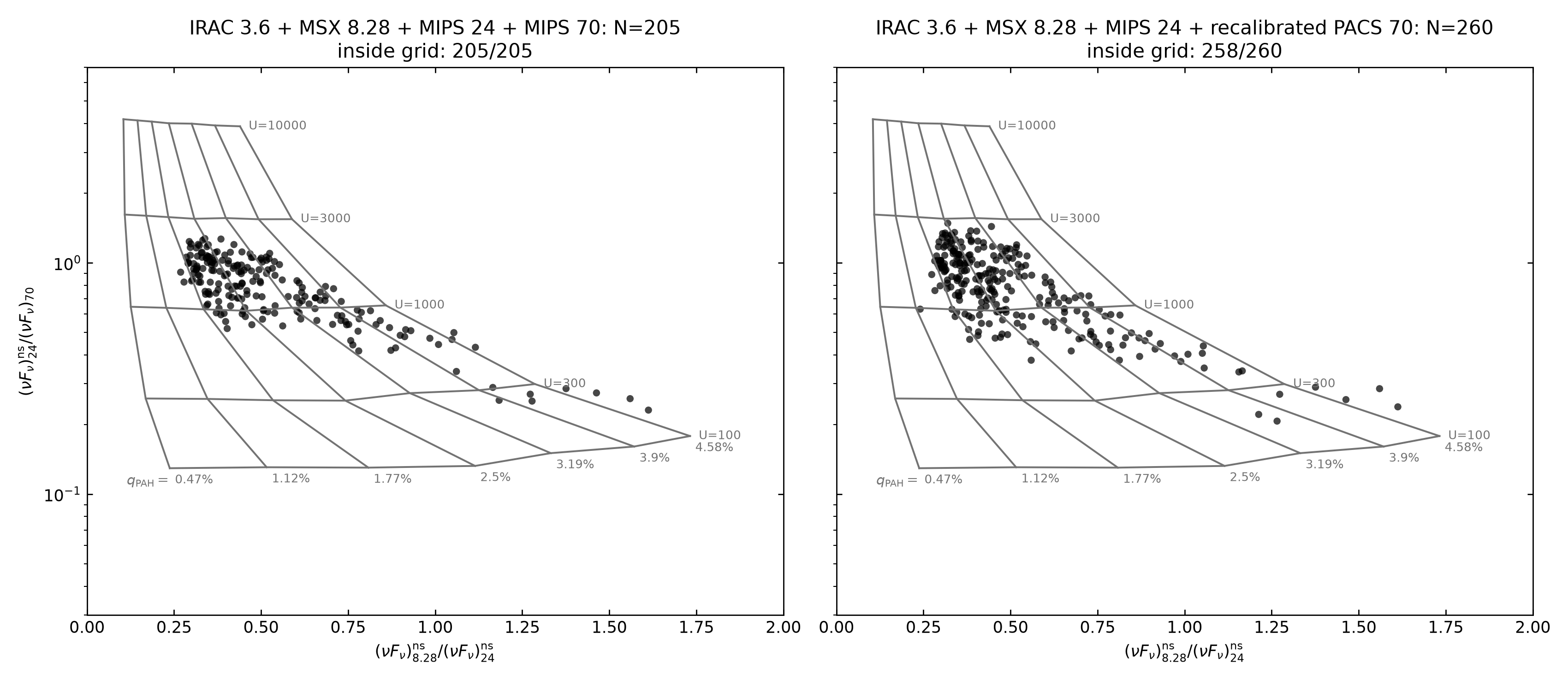}
\caption{{Infrared flux ratios derived using native MIPS 70~$\mu$m (left) and recalibrated PACS 70~$\mu$m (right). Gray lines show the filter-matched DL07 model grid, and black points show the measured cell colors. The two panels contain 205 and 260 cells, of which 205 and 258, respectively, lie within the numerical convex hull of the model-grid nodes in the plotted $x$--$\log_{10}y$ plane.}}
\label{fig:ratio_ratio_diagram}
\end{figure*}

\begin{figure*}[!t]
\centering
\includegraphics[width=0.95\textwidth]{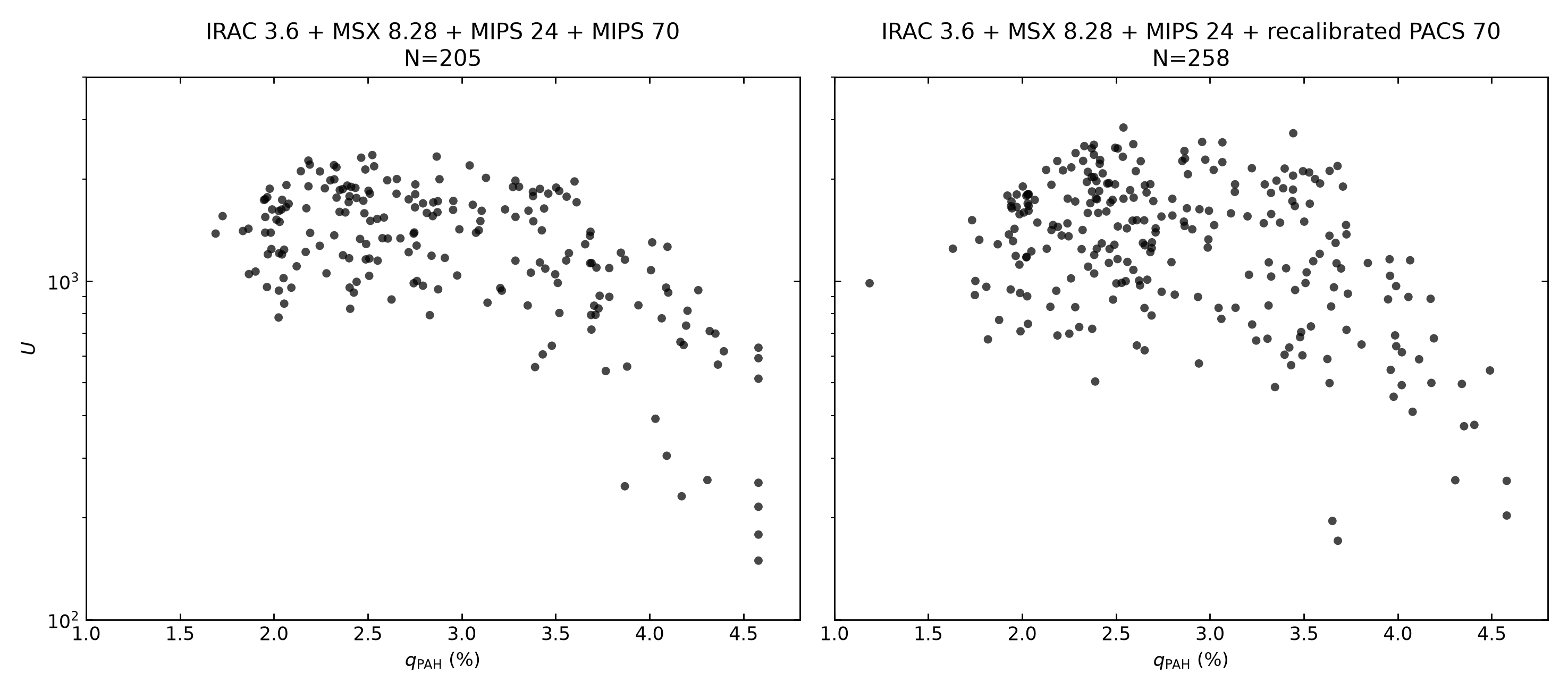}
\caption{{Interstellar radiation-field intensity $U$ versus PAH mass fraction $q_{\rm PAH}$ obtained by Delaunay interpolation for the native-MIPS 70~$\mu$m (left) and recalibrated-PACS 70~$\mu$m (right) combinations. Black points show the interpolated values for 205 and 258 cells, respectively.}}
\label{fig:U-qPAH}
\end{figure*}

\subsection{Dust-processed Radiation Pressure}\label{subsec:dust}

Dust absorbs stellar UV and optical photons and reradiates their energy in the infrared. In an optically thick shell, repeated absorption can increase the momentum deposited by radiation \citep{2009ApJ...703.1352K}. For an isotropic radiation field, the corresponding pressure is

\begin{equation}
    P_{\rm IR}=\frac{1}{3}u,
    \label{eq:pir}
\end{equation}
where $u$ is the total radiation energy density. We estimate $u$ with the silicate--graphite--PAH dust models of \citet[hereafter DL07]{2007ApJ...657..810D}. These models combine carbonaceous and amorphous-silicate grains with size distributions consistent with Milky Way extinction \citep{2001ApJ...563..842W} and allow the polycyclic aromatic hydrocarbon (PAH) mass fraction to vary. The radiation field is expressed as a scale factor $U$ relative to the solar-neighborhood interstellar radiation field (ISRF):

\begin{equation}
    u=Uu_{\rm ISRF}.
\end{equation}

Here, $U$ is dimensionless and $u_{\rm ISRF}=8.65\times10^{-13}\,\rm erg\,cm^{-3}$ \citep{1983A&A...128..212M}.

{For each cell, we measure the arithmetic mean surface brightness over the same valid area in the four resolution-adjusted and aligned images at 3.6, 8.28, 24, and 70~$\mu$m. We retain cells for which at least 50\% of the cell area has common valid coverage in all four bands. This criterion gives 260 cells for the adopted recalibrated-PACS combination and 205 cells for the independent native-MIPS combination. We do not apply an additional local-background subtraction because no emission-free off-target region is available near W4 in the Galactic plane. Large-scale foreground and zero-level structure therefore remains a systematic uncertainty.}

{The non-stellar flux density $F_\nu^{\rm ns}$ is obtained by removing the stellar-continuum contribution from the 8.28 and 24~$\mu$m images following \citet{2004ApJS..154..253H}:}
\begin{equation}
    F_\nu^{\rm ns}(8.28\,\mu{\rm m}) = F_\nu(8.28\,\mu{\rm m}) - 0.232\,F_\nu(3.6\,\mu{\rm m}),
\end{equation}
\begin{equation}
    F_\nu^{\rm ns}(24\,\mu{\rm m}) = F_\nu(24\,\mu{\rm m}) - 0.032\,F_\nu(3.6\,\mu{\rm m}).
\end{equation}

{The coefficients were derived from Starburst99 models \citep{1999ApJS..123....3L}. We apply the published 8~$\mu$m correction to the nearby MSX 8.28~$\mu$m band and neglect stellar emission at 70~$\mu$m. Any residual bandpass mismatch contributes to the systematic uncertainty in the inferred dust parameters.}

{Interpolation of the DL07 spectra yields a $U$--$q_{\rm PAH}$ grid in the $\langle\nu F_\nu\rangle^{\rm ns}_{24}/\langle\nu F_\nu\rangle_{70}$ versus $\langle\nu F_\nu\rangle^{\rm ns}_{8.28}/\langle\nu F_\nu\rangle^{\rm ns}_{24}$ plane. Figure~\ref{fig:ratio_ratio_diagram} compares the observed ratios with this grid. We define a measured color as lying inside the model grid when its position falls within at least one simplex of the Delaunay triangulation constructed from all DL07 grid nodes in the $x$--$\log_{10}y$ plane, where $x=\langle\nu F_\nu\rangle^{\rm ns}_{8.28}/\langle\nu F_\nu\rangle^{\rm ns}_{24}$ and $y=\langle\nu F_\nu\rangle^{\rm ns}_{24}/\langle\nu F_\nu\rangle_{70}$. This criterion is equivalent to requiring the point to lie within the numerical convex hull of the model nodes. Because the plotted constant-$U$ and constant-$q_{\rm PAH}$ curves do not explicitly trace every edge of the triangulated hull, some points may visually appear outside the line mesh while remaining inside the interpolation domain. We assign interpolated parameters only to points inside this domain. Points outside the convex hull remain unassigned rather than being projected onto the nearest grid boundary.}

{Within each containing Delaunay simplex, linear interpolation gives $\log_{10}U$ and $q_{\rm PAH}$, and exponentiation then gives $U$. Of the 260 cells selected with the recalibrated-PACS combination, 258 (99\%) yield interpolated solutions. All 205 cells selected with the native-MIPS combination yield solutions. We use the recalibrated-PACS values for the primary analysis and the native-MIPS values as an independent consistency check.}
{Figure~\ref{fig:U-qPAH} shows the interpolated values of $U$ and $q_{\rm PAH}$. For the adopted recalibrated-PACS combination, $U$ spans approximately $1.7\times10^2$--$2.8\times10^3$, with a median of $1.37\times10^3$. The inferred $q_{\rm PAH}$ values span 1.19\%--4.58\%, with a median of 2.65\%. The 16th--84th percentile range is 2.13\%--3.63\%. The independent native-MIPS combination gives closely consistent distributions.}

\subsection{Warm Ionized Gas Pressure}\label{subsec:warm}
The thermal pressure of the warm ionized gas is given by the ideal-gas relation
\begin{equation}
    P_{\rm HII}=(n_{\mathrm{e}}+n_{\mathrm{H}}+n_{\mathrm{He}})kT_{\rm e},
    \label{PHII}
\end{equation}

\noindent where $T_{\rm e}$ is the electron temperature of the warm ionized gas, $k$ is Boltzmann's constant, and $n_{\mathrm{e}}$, $n_{\mathrm{H}}$, and $n_{\mathrm{He}}$ are the electron, hydrogen-ion, and helium-ion densities, respectively. For fully ionized hydrogen and singly ionized helium, charge neutrality gives $n_{\mathrm{e}}=n_{\mathrm{H}}+n_{\mathrm{He}}$, and therefore $P_{\rm HII}\simeq2n_{\mathrm{e}}kT_{\rm e}$. We estimate $n_{\mathrm{e}}$ and $T_{\rm e}$ at each LAMOST fiber position. Following \citet{1977ApJ...211..115R},
\begin{equation}
    T_{\rm e}=23.5\left(W_{\rm H\alpha}^2-W_{\rm [N\,II]}^2\right).
    \label{eq:tewidth}
\end{equation}
{Here, $T_{\rm e}$ is in kelvin, and $W_{\rm H\alpha}$ and $W_{\rm [N\,II]}$ are the observed FWHMs of H$\alpha$ and [N\,{\sc II}]~$\lambda6584$ in $\rm km\,s^{-1}$. Their instrumental widths are nearly identical because the lines are close in wavelength and therefore cancel to first order in the difference of the squared widths. The method also assumes the same nonthermal broadening for H$\alpha$ and [N\,{\sc II}].}

\begin{figure}[ht!]
\centering
\includegraphics[width=\columnwidth]{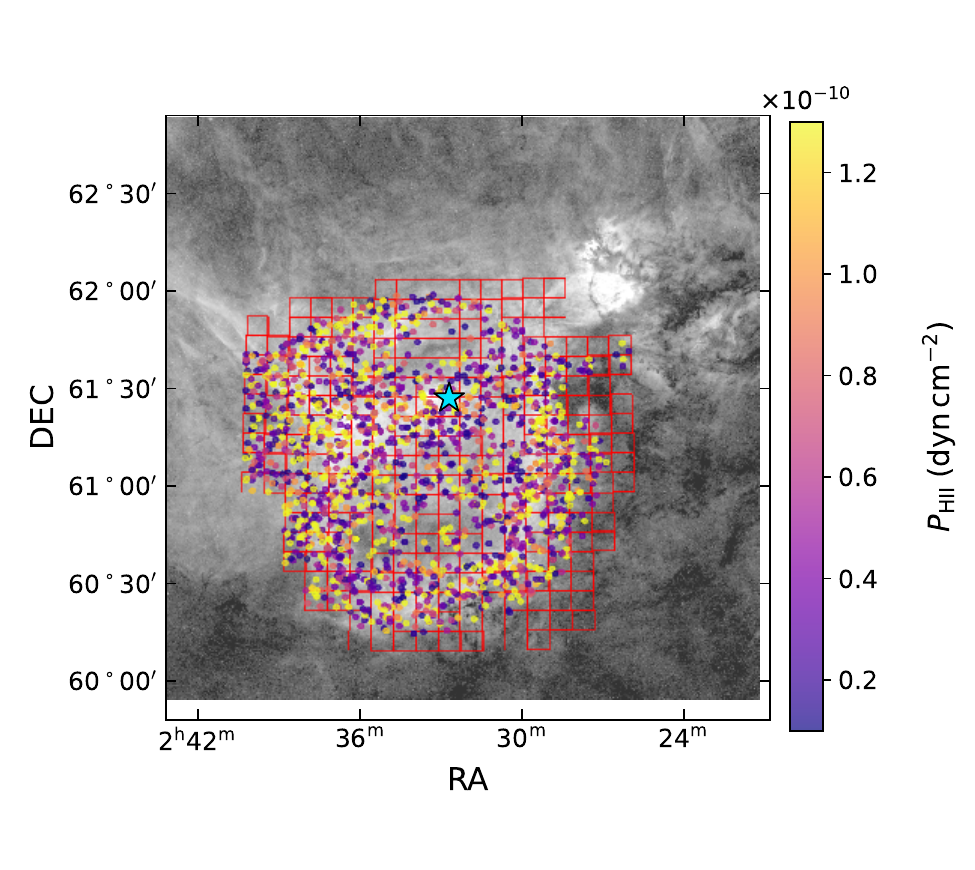}
\caption{LAMOST MRS-N fiber positions in W4. Each point is color-coded by the warm-ionized-gas pressure measured from that spectrum. The cyan star marks IC~1805.}
\label{fig:WIG}
\end{figure}

The electron density is estimated from the [S\,{\sc II}] doublet ratio using the approximation of \citet{2014A&A...561A..10P}:
\begin{align}
\log(n_e[\rm cm^{-3}]) &= 0.0543 \tan{\left(-3.0553R + 2.8506\right)} + 6.98 \nonumber\\
    &\quad - 10.6905R + 9.9186R^2 - 3.5442R^3,
\end{align}
where $R=I(\mbox{[S\,{\sc II}]}~\lambda6717)/I(\mbox{[S\,{\sc II}]}~\lambda6731)$. The approximation is valid for $R<1.42$. At larger ratios, the diagnostic approaches its low-density limit and does not provide a reliable density.

{Of the 2494 selected LAMOST spectra toward W4, 2260 fall within the 286 analysis cells after the W3 mask is applied (Figure~\ref{fig:WIG}). Of the 2494 selected LAMOST spectra toward W4, 2260 fall within the 286 analysis cells after the W3 mask is applied (Figure~\ref{fig:WIG}). We calculate $P_{\rm HII}$ only for fibers with S/N $>3$ and reliable measurements of both $T_{\rm e}$ and $n_{\rm e}$. Each cell is then assigned the median $P_{\rm HII}$ of its valid fiber measurements.}

\begin{figure*}[ht!]
\centering
\includegraphics[width=1.0\textwidth]{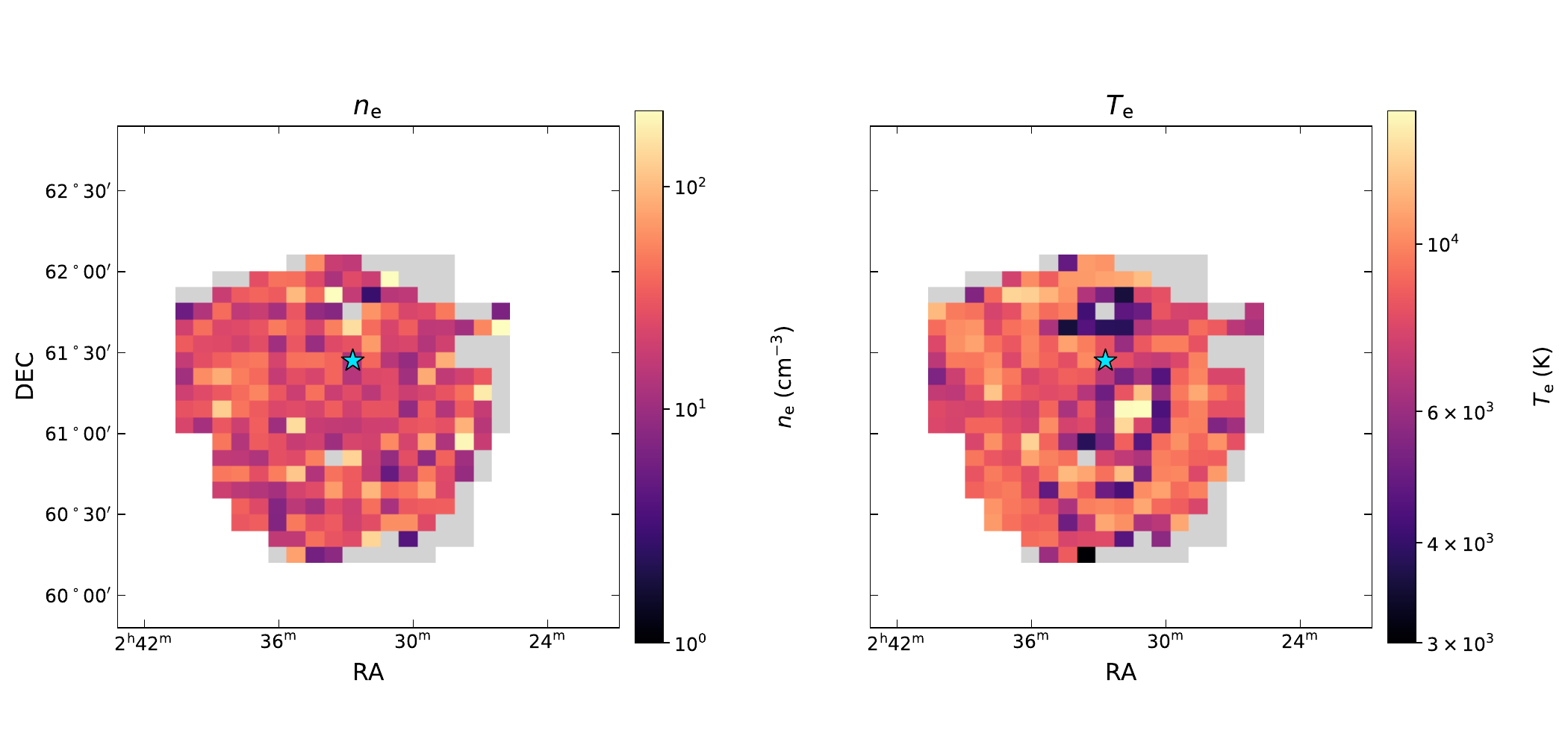}
\caption{Maps of electron density $n_{\rm e}$ (left) and electron temperature $T_{\rm e}$ (right) in W4. Gray cells lack reliable measurements. Most measured densities are approximately $1$--$100~\mathrm{cm^{-3}}$. The cyan star marks IC~1805 in each panel.}
\label{fig:emap}
\end{figure*}

The resulting maps are shown in Figure~\ref{fig:emap}. Most densities are between 1 and $100~\mathrm{cm^{-3}}$, while the temperatures span approximately 4000--12,000~K. The temperature map shows only modest structure. Since $T_{\rm e}$ is derived from a small difference between two squared line widths, values from marginally resolved or complex profiles are less secure.

\subsection{Hot Gas Pressure}


For hot ($T\gtrsim10^6$~K) gas heated by stellar winds and supernovae, we estimate the thermal pressure as

\begin{equation}
    P_{\mathrm{X}}=1.9n_{\mathrm{X}}kT_{\mathrm{X}},
    \label{Eq:PX}
\end{equation}
where $n_{\rm X}$ and $T_{\rm X}$ are the electron density and temperature of the X-ray-emitting plasma. The factor 1.9 assumes fully ionized helium with a mass fraction of 0.25 \citep{2016A&A...594A..13P}.


Each spectrum is fitted in XSPEC Version 12.15.1 with an absorbed, optically thin thermal-plasma model, \texttt{phabs*vmekal} \citep{1985A&AS...62..197M,1986A&AS...65..511M,1995ApJ...438L.115L}. The relevant fit parameters are the absorbing column $N_{\rm H}$, plasma temperature $kT$, and model normalization,
\begin{equation}
 {\rm norm}=\frac{10^{-14}}{4\pi[D_{\rm A}(1+z)]^2}
 \int n_{\rm e}n_{\rm H}\,dV,
 \label{eq:xnorm}
\end{equation}
where $D_{\rm A}$ is the angular-diameter distance and $z=0$ for W4. {The inferred temperature and normalization depend on the adopted abundance pattern and on any parameters held fixed during the fit. These choices are therefore part of the systematic uncertainty in $P_{\rm X}$.}

The fitted $kT$ gives $T_{\rm X}$. Assuming a uniform plasma with $n_{\rm e}\simeq1.2n_{\rm H}$ and a volume filling factor $f$, Equation~\ref{eq:xnorm} gives

\begin{equation}
    n_{\rm X}=\left[
    \frac{1.2\,4\pi[D_{\rm A}(1+z)]^2\,{\rm norm}}
    {10^{-14}fV}\right]^{1/2}.
    \label{eq:nx}
\end{equation}
The adopted filling factor is $f=1$. For each extraction region, $V$ is the projected physical area multiplied by an assumed line-of-sight depth of 80~pc, approximately twice the projected radius of W4. {Since $P_{\rm X}\propto(fV)^{-1/2}$, the unknown filling factor and geometry are major sources of systematic uncertainty.}

\begin{figure}[ht!]
\centering
\includegraphics[width=\columnwidth]{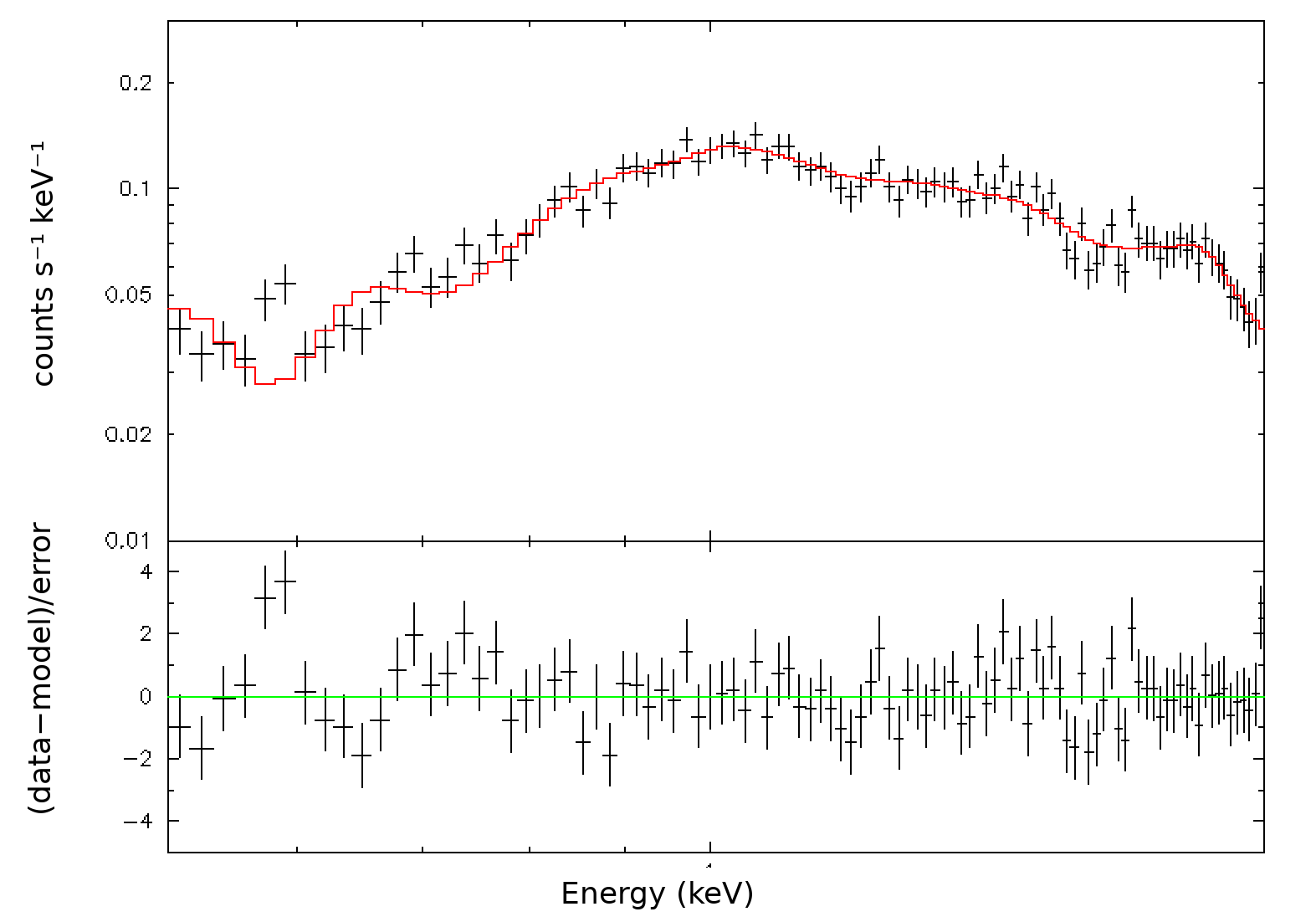}
\hfill
\includegraphics[width=\columnwidth]{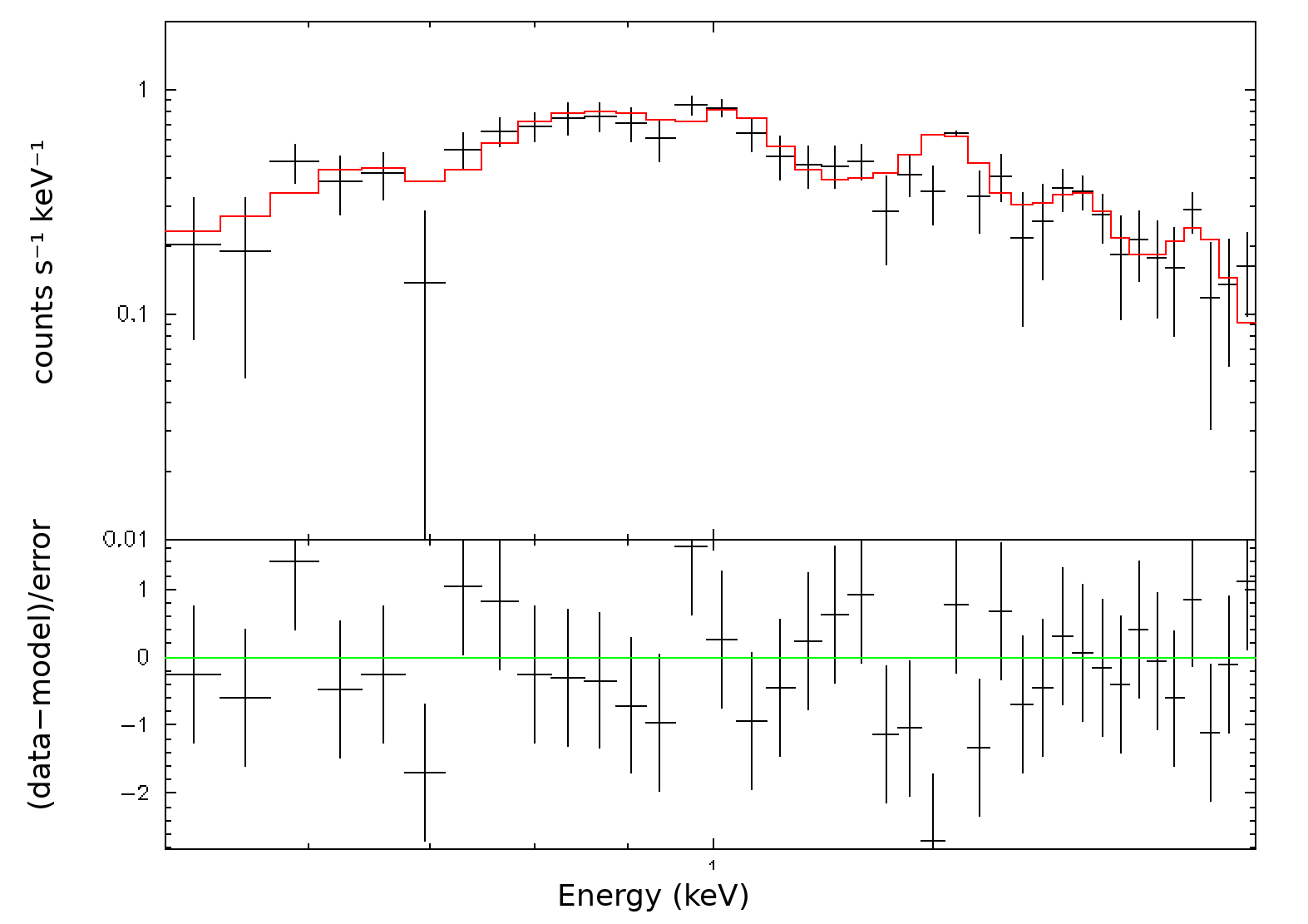}
\caption{Chandra/ACIS (top) and XMM-Newton/EPIC-pn (bottom) spectra extracted from the same central region of W4. Black points show the data, and the red curves are the best-fitting absorbed thermal-plasma models. The residual subpanels give $\chi=(\mathrm{data}-\mathrm{model})/\mathrm{error}$.}
\label{fig:xspec}
\end{figure}

The X-ray data cover 42 cells. Figure~\ref{fig:xspec} compares the best-fitting 0.5--2.0~keV models for the central region observed with Chandra/ACIS and XMM-Newton/EPIC-pn. The Chandra fit gives ${\rm norm}=8.024\times10^{-4}$, $kT=0.64\pm0.05$~keV, and $N_{\rm H}=(4.6\pm0.6)\times10^{21}\,\mathrm{cm^{-2}}$, with $\chi^2=111.17$ for 84 degrees of freedom ($\chi_\nu^2=1.32$). The XMM-Newton fit gives ${\rm norm}=3.69\times10^{-3}$, $kT=0.4\pm0.2$~keV, and $N_{\rm H}=(7.8\pm4.6)\times10^{21}\,\mathrm{cm^{-2}}$, with $\chi^2=31.42$ for 22 degrees of freedom ($\chi_\nu^2=1.43$). The temperatures and column densities agree within the uncertainties. Spectra outside the central region have lower S/N and typically give $\chi_\nu^2\simeq2$--3. {We use these fits only to search for broad spatial trends and do not regard small cell-to-cell differences in $P_{\rm X}$ as significant.}

\section{Results} \label{sec:results}
\begin{figure*}[ht!]
\centering
\includegraphics[width=0.9\textwidth]{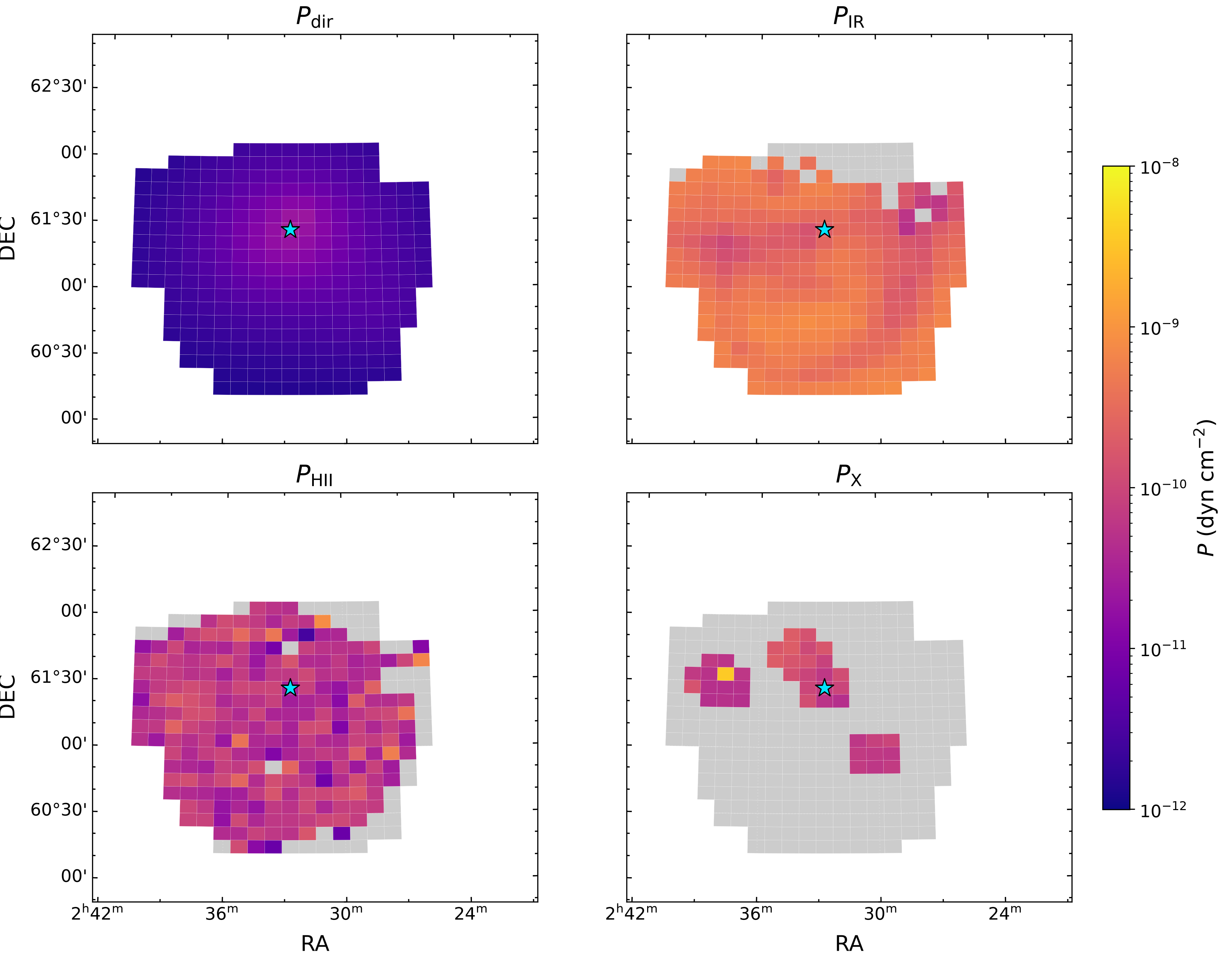}
\caption{Maps of $P_{\rm dir}$ (upper left), $P_{\rm IR}$ (upper right), $P_{\rm HII}$ (lower left), and $P_{\rm X}$ (lower right). The common color scale is logarithmic and is given in $\mathrm{dyn\,cm^{-2}}$. Gray cells lack reliable measurements for the corresponding component. The cyan star marks IC~1805 in each panel. {The $P_{\rm IR}$ map is based on the recalibrated PACS 70~$\mu$m data and contains reliable measurements for 258 of the 286 cells. The $P_{\rm X}$ values assume an 80~pc line-of-sight depth.}}
\label{fig:maps}
\end{figure*}

Figure~\ref{fig:maps} shows the maps of $P_{\rm dir}$, $P_{\rm IR}$, $P_{\rm HII}$, and $P_{\rm X}$. $P_{\rm dir}$ peaks near IC~1805 and decreases outward. The adopted infrared analysis provides $P_{\rm IR}$ for 258 cells and therefore samples most of the 286-cell grid. The $P_{\rm IR}$ distribution is neither centrally concentrated like $P_{\rm dir}$ nor enhanced along the shell surrounding the central cavity. Instead, some of the lowest $P_{\rm IR}$ values occur along substantial portions of the shell, whereas higher values are more common toward the outer part of W4. $P_{\rm HII}$ is comparatively uniform across much of W4 but is locally enhanced along parts of the shell relative to the cavity. The sparse $P_{\rm X}$ measurements show no obvious large-scale pattern.

\begin{figure}[ht!]
\centering
\includegraphics[width=0.44\textwidth]{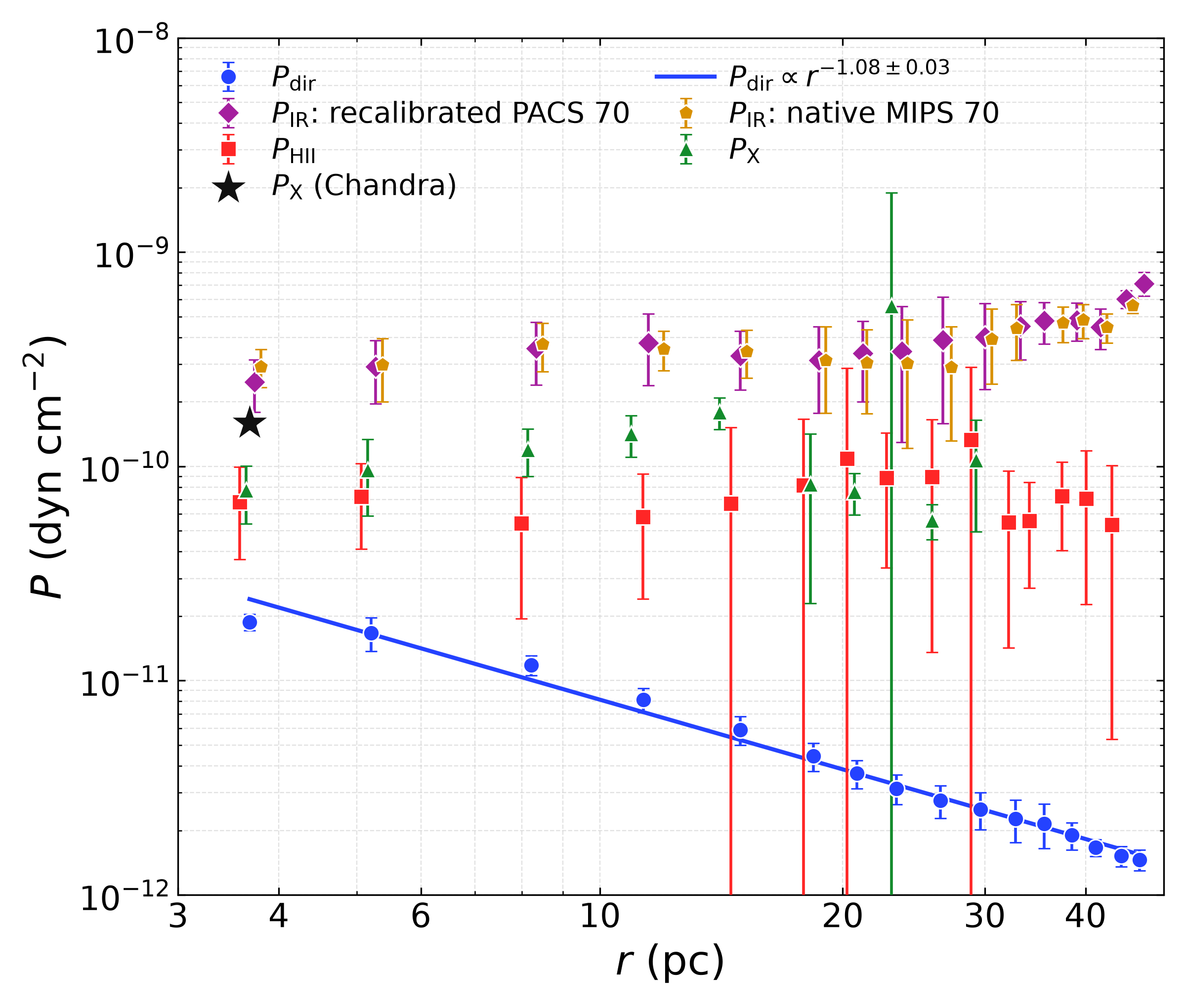}
\caption{Pressure components versus projected distance from IC~1805. {The symbols show the binned arithmetic mean pressures, and the vertical error bars show the $1\sigma$ scatter. The blue line is an unweighted log--log fit to the binned mean $P_{\rm dir}$ values. The large filled black star shows the independent Chandra value, $P_{\rm X}=1.59\times10^{-10}\,\mathrm{dyn\,cm^{-2}}$, calculated with the adopted 80~pc line-of-sight depth. No uncertainty is available.}}
\label{fig:P}
\end{figure}

Figure~\ref{fig:P} plots the pressures against the projected distance $r$ from IC~1805. This radial coordinate differs from the three-dimensional star--cell separation $r_i$ in Equation~\ref{eq:pdir}. We adopt the $P_{\rm IR}$ values from the recalibrated-PACS combination for the primary analysis and show the native-MIPS combination as an independent comparison. To reduce crowding while retaining the innermost measurements, we use a dedicated 3--4~pc radial bin followed by 3~pc-wide bins at larger radii. The symbols show the arithmetic mean pressure in each bin, the vertical error bars show the $1\sigma$ scatter, and each symbol is placed at the median radius of the contributing measurements. Small component-dependent offsets in logarithmic radius are applied only to the lower-pressure components to reduce overlap. The $P_{\rm dir}$ positions are not shifted. The independent Chandra measurement is shown separately without an error bar because an uncertainty in $P_{\rm X}$ was not available.

An unweighted linear fit in log--log space to the binned mean pressures shown in Figure~\ref{fig:P} gives $\log_{10}[P_{\rm dir}/(\mathrm{dyn\,cm^{-2}})]=(-1.08\pm0.03)\log_{10}(r/\mathrm{pc})-(10.01\pm0.04)$. The mean $P_{\rm dir}$ is $(1.88\pm0.16)\times10^{-11}\,\mathrm{dyn\,cm^{-2}}$ in the innermost 3--4~pc bin and declines to approximately $1.5\times10^{-12}\,\mathrm{dyn\,cm^{-2}}$ near the outer boundary. The quoted uncertainty for the inner bin is the $1\sigma$ cell-to-cell scatter rather than an error on the mean.

In the innermost 3--4~pc bin, the mean $P_{\rm IR}$ is $(2.47\pm0.68)\times10^{-10}\,\mathrm{dyn\,cm^{-2}}$, where the uncertainty is again the $1\sigma$ cell-to-cell scatter. The recalibrated-PACS measurements give mean $P_{\rm IR}\simeq(2.8$--$3.6)\times10^{-10}\,\mathrm{dyn\,cm^{-2}}$ in most radial bins inside 30~pc and show an increase beyond approximately 25--30~pc, reaching $6.1\times10^{-10}\,\mathrm{dyn\,cm^{-2}}$ in the 40--45~pc bin and approximately $7.1\times10^{-10}\,\mathrm{dyn\,cm^{-2}}$ near the outer boundary. The native-MIPS measurements show the same behavior, indicating that the outward rise is not produced by the PACS recalibration. The two-dimensional map shows relatively low $P_{\rm IR}$ along substantial portions of the shell, so the broad radial rise should not be interpreted as a shell enhancement. $P_{\rm IR}$ exceeds $P_{\rm dir}$ throughout the measured radial range. Where measured, $P_{\rm HII}$ generally lies between $P_{\rm IR}$ and $P_{\rm dir}$; it has no monotonic radial gradient, although it is locally enhanced along the shell. The spatially resolved $P_{\rm X}$ measurements also show no evident radial trend and generally lie between $P_{\rm IR}$ and $P_{\rm dir}$ where available. For the same central extraction region and the adopted 80~pc line-of-sight depth, we obtain $P_{\rm X}=1.59\times10^{-10}\,\mathrm{dyn\,cm^{-2}}$ from Chandra and $P_{\rm X}\simeq2.14\times10^{-10}\,\mathrm{dyn\,cm^{-2}}$ from XMM-Newton; these independently derived values are comparable. The limited X-ray footprint, the low S/N of the outer spectra, and the uncertain emitting volume preclude a stronger conclusion about the hot gas.

\section{Discussion} \label{sec:discussion}
\subsection{The Radial Scaling of Direct Radiation Pressure}
The radial pressure profiles in W4 show a different ordering of the feedback pressure terms from that reported for 30 Doradus. \citet{2011ApJ...731...91L} found that direct stellar radiation pressure is generally the largest term within a projected radius of approximately 75 pc from R136, while warm ionized gas pressure dominates at larger radii. In W4, the dust-model estimate of \(P_{\rm IR}\) exceeds \(P_{\rm dir}\) in every sampled radial bin. We speculate that this difference may be related to the different evolutionary stages of these two \ion{H}{2} regions, as well as differences in their dust content and spatial distribution.

An unattenuated central point source produces a direct radiation pressure profile of \(P_{\rm dir}\propto r^{-2}\). The profile reported by \citet{2011ApJ...731...91L} for 30 Doradus approximately follows this scaling with projected distance. For W4, using the adopted stellar distances, we obtain a shallower profile, \(P_{\rm dir}\propto r^{-1.08\pm0.03}\). In the radial profile, $r$ is the projected distance from IC~1805, while the dilution of each star's radiation is calculated using its three-dimensional separation $r_i$ from the cell center (Equation~\ref{eq:pdir}). The OB stars are distributed across the field and have individual catalog distances, so their separations from a given cell do not follow a single central-source geometry. The resulting radial dependence therefore reflects the combined contributions of stars at different angular positions and line-of-sight distances.

As described in Section~\ref{subsec:direct}, all gas cells are assigned the same heliocentric distance of 2108~pc, while each star retains its catalog distance. This treatment includes line-of-sight offsets between the stars and the assumed gas positions, but it does not reconstruct the three-dimensional distribution of the gas. Any depth structure within W4 is neglected. Departures of individual cells from the adopted distance would change the star--cell separations and hence the inferred pressure, especially for stars and cells that are close in projection.

The fitted slope is therefore conditional on both the adopted stellar distances and the common-distance approximation for the gas cells. Because each stellar contribution scales as $r_i^{-2}$, uncertainties in stellar distances and gas depth can affect the pressure nonlinearly and alter the radial profile. Although the calculated profile is shallower than the central-point-source expectation, a quantitative physical interpretation of this difference requires propagation of the stellar-distance uncertainties and tests of plausible line-of-sight gas distributions.

\subsection{PAH Fraction}\label{subsec:pah}
\begin{figure}[ht!]
\centering
\includegraphics[width=0.44\textwidth]{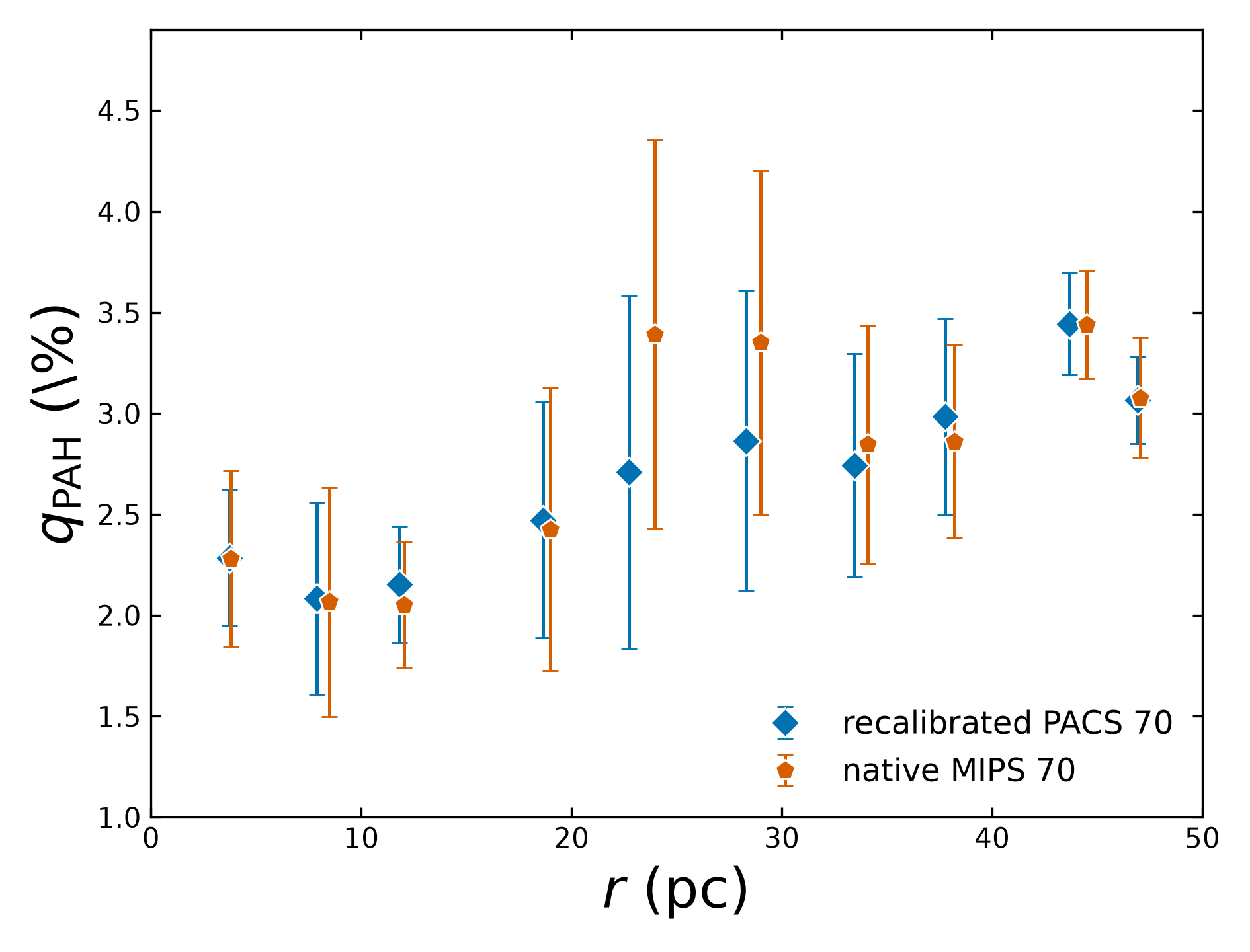}
\caption{PAH mass fraction versus projected distance from IC~1805 for the recalibrated-PACS and native-MIPS combinations. The symbols show the median in each radial bin, and the vertical error bars give the $1\sigma$ scatter. Small horizontal offsets are applied to the binned symbols to reduce overlap.}
\label{fig:qpah-radius}
\end{figure}

The recalibrated-PACS solution gives a median PAH mass fraction of 2.65\%. This is below the commonly adopted value of about 4.6\% for local diffuse Milky Way dust in the DL07 model \citep{2001ApJ...554..778L,2001ApJ...548..296W,2007ApJ...657..810D}, but lies within the range measured in the Magellanic Clouds \citep{2019ApJ...876...62C}. Figure~\ref{fig:qpah-radius} shows that, despite local variations, $q_{\rm PAH}$ tends to increase with projected distance from IC~1805. Values of approximately 2\%--2.5\% are typical within 20~pc, increasing to about 3\%--3.5\% beyond 35~pc. The radial profile is not monotonic: it reaches 3.44\% at 40--45~pc and declines to 3.07\% at 45--50~pc, where only five cells are available.

The distribution in Figure~\ref{fig:U-qPAH} provides a physical context for this trend: cells with higher inferred radiation-field intensities generally have smaller $q_{\rm PAH}$. This behavior may reflect PAH processing or depletion in strongly irradiated gas. However, both $U$ and $q_{\rm PAH}$ are inferred from the same broadband colors, and the observed distribution alone does not distinguish PAH destruction from variations in the dust components mixed along the line of sight.

This interpretation is consistent with observations of other \ion{H}{2} regions. Spatially resolved studies of M17 and NGC~3603 show that PAH emission is suppressed near the ionizing stars and becomes stronger relative to hot-dust emission farther from the central clusters \citep{2007ApJ...660..346P,2007ApJ...665..390L}. Direct estimates also reveal depressed $q_{\rm PAH}$ within Magellanic-Cloud \ion{H}{2} regions \citep{2019ApJ...876...62C}. For most of the 99 Galactic \ion{H}{2} regions studied by \citet{2018RAA....18...91T}, only upper limits of $q_{\rm PAH}<0.47\%$ could be obtained, well below the local diffuse Milky Way value. \citet{2026arXiv260920295L} further found a stronger deficit at 3.3~$\mu$m than at stellar-subtracted 8~$\mu$m within LMC \ion{H}{2} regions, suggesting that the smaller 3.3~$\mu$m carriers are more susceptible to destruction or transformation.

\subsection{Shell-enhanced Ionized Gas}
SDSS-V Local Volume Mapper observations of M20 show a radial decrease in electron density but little variation in electron temperature \citep{2025arXiv251202802S}. W4 also has a relatively uniform temperature, but its density and warm-gas pressure peak locally along parts of the shell instead of declining monotonically with radius.

The enhancement agrees with the classical wind-blown-bubble picture, in which winds and photoionization evacuate a central cavity and sweep gas into a dense shell \citep{1977ApJ...218..377W}. Simulations also produce dense, partly ionized shells after the initial driving phase \citep{2022Galax..10...37D}. The correspondence between the high-pressure cells and the shell therefore supports compression of the warm ionized gas. The present measurements do not, however, separate the dynamical effects of winds from those of photoionization, and projection may place unrelated ionized gas along the same sight lines.

{Orion's Veil bubble provides a useful comparison. Its northeastern sector is dominated by photoionized gas, whereas its southwestern sector contains wind-heated plasma traced by diffuse X-ray emission. Using FAST H~I kinematics, \citet{2026SciA...12.0787L} found that the two sectors have comparable thermal pressures, but the wind-driven sector expands faster and carries approximately twice the kinetic energy of the photoionization-driven sector. Thus, comparable instantaneous pressure terms do not necessarily imply equal dynamical effects on the surrounding shell. Combining spatially resolved pressure measurements with gas kinematics will be important for determining how the feedback components measured in W4 shape its large-scale structure.}

{A complementary view at an earlier evolutionary stage is provided by the ultra-compact \ion{H}{2} region in IRAS~18530+0215. \citet{2026arXiv260827913Z} found that direct radiation dominates its outward pressure and that the temperatures, velocity dispersions, and virial parameters of nearby dense cores are enhanced within approximately 0.3~pc, although the region remains confined by the surrounding dense filament. Together with the enhancement of warm-ionized-gas pressure along parts of the W4 shell, this result illustrates how the spatial imprint of feedback depends on both evolutionary stage and the structure of the surrounding gas.}

\subsection{Scope and Systematic Uncertainties}
{The pressure maps do not cover exactly the same area. $P_{\rm dir}$ is available across the full grid, the adopted $P_{\rm IR}$ measurement covers 258 of 286 cells, $P_{\rm HII}$ is set by the LAMOST sampling and line diagnostics, and $P_{\rm X}$ is limited by the X-ray footprints and spectral quality. We therefore compare pressure components only where the relevant measurements are available and do not interpret the maps as uniformly sampled across W4.}

The absolute pressure scales are subject to additional systematic uncertainties. $P_{\rm dir}$ depends on the adopted OB-star catalog, luminosities, stellar distances, and assumed distance of the gas cells. The field-of-view selection does not by itself establish physical association of every star with W4. Equation~\ref{eq:pdir} represents incident momentum flux rather than the momentum necessarily coupled to the gas. $P_{\rm IR}$ depends on the PACS--MIPS cross-calibration, the use of four finite bandpasses to locate each cell within the DL07 grid, and the assumption that a single dust model represents each line of sight. Bandpass differences and mixtures of dust exposed to different radiation fields can shift the measured colors and inferred $U$ and $q_{\rm PAH}$. The $P_{\rm HII}$ values depend on the line-width temperature method and its assumption of common nonthermal broadening, while $P_{\rm X}$ is especially sensitive to the adopted filling factor and emitting volume. These limitations affect the absolute values more strongly than the qualitative spatial trends emphasized here.

\section{Conclusion} \label{sec:conclusion}
{This study combines an OB-star catalog with optical, infrared, and X-ray data to spatially resolve and compare four feedback-related pressure components across W4. The adopted infrared analysis uses IRAC 3.6~$\mu$m, MSX 8.28~$\mu$m, MIPS 24~$\mu$m, and recalibrated PACS 70~$\mu$m measurements and provides dust parameters for 258 spatial cells. The main results are:}

\begin{enumerate}
    \item The radial pressure profiles show that $P_{\rm IR}$ exceeds $P_{\rm dir}$ throughout the measured range, including within 3--4~pc of IC~1805, and exceeds it by more than two orders of magnitude near the outer boundary. Where measured, $P_{\rm HII}$ and $P_{\rm X}$ generally lie between these two components, although individual cells and the $P_{\rm X}$ profile at 22--25~pc are exceptions.
 
    \item Direct radiation pressure decreases with projected radius as $P_{\rm dir}\propto r^{-1.08\pm0.03}$ for the adopted individual stellar distances and common gas-cell distance. The calculated profile is shallower than the $r^{-2}$ relation for a central point source.
 
    \item The $P_{\rm IR}$ map does not show a systematic shell enhancement, and relatively low values occur along substantial portions of the shell. The radial profile shows a broad outward increase beyond approximately 25--30~pc, also seen with the native-MIPS combination. This radial behavior should not be interpreted as a localized shell enhancement. $P_{\rm HII}$ is locally enhanced along parts of the shell but shows no monotonic radial trend. The limited $P_{\rm X}$ measurements show no clear radial trend within their uncertainties.
 
    \item The inferred PAH mass fraction has a median of 2.65\%. It generally increases from approximately 2\%--2.5\% within 20~pc to about 3\%--3.5\% beyond 35~pc, although the profile is not monotonic. The radial variation and the tendency for smaller $q_{\rm PAH}$ at higher inferred radiation-field intensities may reflect PAH processing, but do not by themselves demonstrate PAH destruction.
\end{enumerate}

{Applying this analysis to a larger, consistently selected sample of Galactic \ion{H}{2} regions is the natural next step. Better matched optical, infrared, and X-ray coverage would reduce the remaining selection effects and allow the balance and spatial distribution of feedback pressures to be examined as functions of region size, ionizing population, and evolutionary stage.}

\begin{acknowledgments}
This work is supported by the National Key R\&D Program of China ( Nos. 2021YFA1600401 and 2021YFA1600400) and the National Natural Science Foundation of China (NSFC) (Nos. 12090041 and 12090040). ZZ is supported by National Key R\&D Program of China (Nos. 2023YFC2206403 and 2024YFA1611602). ZZ is also supported by NSFC grants (Nos. 12588202 and 12373012) and CMS-CSST-2025-A08. This work made use of the data from LAMOST (Large Sky Area Multi-Object Fiber Spectroscopic Telescope, also known as the Guoshoujing Telescope) (https://cstr.cn/31118.02.LAMOST). LAMOST is a Chinese national mega-science facility, operated by National Astronomical Observatories, Chinese Academy of Sciences.  This research has made use of the SIMBAD database, operated at CDS, Strasbourg, France, and the NASA/IPAC Infrared Science Archive, which is funded by the National Aeronautics and Space Administration and operated by the California Institute of Technology.
\end{acknowledgments}

\bibliography{references}{}
\bibliographystyle{aasjournalv7}

\end{document}